\documentclass[11pt,a4paper]{article}
\usepackage[T1]{fontenc}
\usepackage[utf8]{inputenc}
\usepackage{lmodern}
\usepackage[a4paper,margin=23mm]{geometry}
\usepackage{amsmath,amssymb,graphicx,microtype}
\usepackage{caption}
\usepackage{cite}
\usepackage[hidelinks]{hyperref}
\usepackage{placeins}
\newcommand{\papertitle}{Semiconductor Wafer-Integrated Bound-State-in-the-Continuum Cavities Validated by Lasing}
\newcommand{\paperauthors}{%
  Karolina Bogdanowicz\textsuperscript{1,2},
  Tomasz Fąs\textsuperscript{3},
  Jan Muszalski\textsuperscript{2},
  Marek Ekielski\textsuperscript{2},\\
  Jan Suffczyński\textsuperscript{3},
  Anna Szerling\textsuperscript{2,*},
  Tomasz Czyszanowski\textsuperscript{1,*}
}
\newcommand{\paperaffiliations}{%
  \\[0.8em]
  \small\textsuperscript{1}Photonics Group, Institute of Physics,
  Lodz University of Technology,\\
  \small ul. Wólczańska 219, 90-451 Łódź, Poland
  \\[0.3em]
  \small\textsuperscript{2}Łukasiewicz Research Network --
  Institute of Microelectronics and Photonics,\\
  \small al. Lotników 32/46, 02-668 Warsaw, Poland
  \\[0.3em]
  \small\textsuperscript{3}Institute of Experimental Physics,
  Faculty of Physics, University of Warsaw,\\
  \small 02-093 Warsaw, Poland
  \\[0.5em]
  \small\textsuperscript{*}Corresponding authors:
  \href{mailto:tomasz.czyszanowski@p.lodz.pl}
  {tomasz.czyszanowski@p.lodz.pl}
   \href{mailto:anna.szerling@imif.lukasiewicz.gov.pl}
  {anna.szerling@imif.lukasiewicz.gov.pl},
}

\newif\ifjournalversion
\journalversionfalse

\newcommand{\suppfig}[1]{S#1}

\newcommand{\suppsec}[1]{S#1}
\hypersetup{pdftitle={Semiconductor Wafer Integrated Bound State in the Continuum Cavities Validated by Lasing},pdfauthor={Karolina Bogdanowicz et al.}}

\journalversionfalse
\title{\bfseries\papertitle}
\author{\paperauthors\paperaffiliations}
\date{}
\begin{document}
\maketitle
\begin{abstract}
Bound states in the continuum (BICs) enable optical resonances with
exceptionally high quality factors (\emph{Q}) in photonic structures coupled to
the radiation continuum. Their implementation in conventional
semiconductor platforms, however, remains constrained by the
refractive-index contrast required for in-plane waveguiding and by the
need to suppress substrate-directed diffraction channels.

Here we generalize and experimentally validate a strategy for realizing
high-\emph{Q} resonances derived from symmetry-protected BICs (SP-BICs) in
periodic photonic structures integrated with distributed Bragg
reflectors (DBRs), enabling their implementation directly on
high-refractive-index semiconductor platforms. Our theoretical analysis
shows that symmetry protection combined with DBR-mediated suppression of
radiative leakage through selected diffraction orders enables high-\emph{Q}
SP-BIC-derived resonances even when the periodic structure has a
refractive index comparable to or lower than that of the underlying
material platform. By relaxing the conventional index-guiding
requirement, the approach removes the need for a high-index periodic
structure and broadens the accessible material combinations, including
all-semiconductor implementations. We show that this concept applies to
both one- and two-dimensional periodic systems.

As a representative experimental realization, we implement a
one-dimensional SiO\textsubscript{2} grating on an arsenide heterostructure grown on a
GaAs substrate, comprising a GaAs/AlAs DBR and InGaAs quantum
wells emitting in the near-infrared. The SiO\textsubscript{2} periodic structure
(\emph{n} \(\approx\) 1.5) has a substantially lower refractive index than the
entire underlying semiconductor platform (\emph{n} \(\approx\) 3.0-3.5),
deliberately implementing the opposite refractive-index configuration to
that conventionally used in guided-mode SP-BIC structures.

Under optical pumping at 10 K, we observe lasing from an
antisymmetric SP-BIC-derived mode, evidenced by a pronounced
threshold in the light--light characteristics, linewidth
narrowing to approximately 40 pm, and changes in photon
statistics consistent with the onset of coherent emission.
We further demonstrate wavelength tuning over a spectral
range of approximately 5 nm by varying the grating geometry
while maintaining the same underlying epitaxial structure.

These results establish a versatile route to high-quality \emph{Q} SP-BIC-derived
resonances without conventional index-guided confinement. The approach
is compatible with established semiconductor fabrication technologies
and provides a pathway toward scalable wafer-level integration of
BIC-based photonic devices.

\end{abstract}

\section{Introduction}\label{sec:m1}

Trapping light in optical resonant cavities enhances photon--matter
interactions, enabling the experimental observation of phenomena that
are otherwise difficult or even impossible to access \cite{r1,r2,r3,r4,r5}. The
design of resonant cavities is primarily driven by the pursuit of high
quality factors (\emph{Q}) combined with minimal optical mode volumes
\cite{r6}. Such resonators provide the physical basis for efficient
light--matter interaction, a key mechanism underpinning diverse
phenomena in quantum optics, photonics, and biophysics. They enable a
wide range of applications---from the control of spontaneous emission
\cite{r7}, lasing \cite{r8,r9,r10}, and high-harmonic generation \cite{r11,r12,r13}
to highly sensitive biological and chemical sensing \cite{r14,r15,r16}.

Photonic structures supporting bound states in the continuum (BICs) have
emerged as a promising approach for realizing high-\emph{Q} cavities capable of
confining light within subwavelength dimensions \cite{r5,r17}. BICs are
theoretically defined as non-radiating electromagnetic resonant modes
that exist in open photonic systems above the light line, where they
coexist with a continuum of radiative states.

BIC-supporting photonic structures are commonly realized as low-loss
dielectric structures with periodic refractive-index modulation
\cite{r17}. Their architecture fundamentally differs from that of
conventional microresonators, in which optical confinement relies on a
Fabry--Pérot resonance established between two reflective elements, such
as metallic mirrors \cite{r18}, distributed Bragg reflectors (as in
vertical-cavity surface-emitting lasers, VCSELs) \cite{r19}, or
high-contrast gratings \cite{r20} and related grating-based reflector
designs, including zero-contrast, monolithic high-contrast, and
inverted-contrast configurations \cite{r21,r22,r23}.

BICs can arise through different mechanisms, including symmetry mismatch
between resonant and radiative modes (symmetry-protected BICs, SP-BICs)
and destructive interference in the far field (interference-based BICs,
IB-BICs). IB-BICs generally require specific parameter conditions,
whereas SP-BICs, which are the focus of this work, persist as long as
the symmetry mismatch responsible for suppressing radiative coupling is
preserved \cite{r24,r25}.

In an ideal laterally infinite and lossless structure, an SP-BIC has
vanishing radiative coupling and an infinite radiative \emph{Q}-factor. In
practical structures, finite-size effects, imperfections and material
losses lead to finite-\emph{Q} states that retain the symmetry-protected
character of the underlying BIC and are commonly referred to as
quasi-BICs.

Throughout this work, the term SP-BIC refers to the underlying
symmetry-protected state and confinement mechanism. Finite-\emph{Q} modes
originating from this state are referred to as symmetry-protected
quasi-BICs or, equivalently, as SP-BIC-derived resonances.

SP-BICs are particularly attractive for practical implementations
because they do not require fine tuning of structural parameters and
persist under parameter variations that preserve the relevant symmetry.
Moreover, in surface-emitting architectures, the resonance wavelength
can be readily engineered through the geometry of the periodic
structure, without modifying the thicknesses of the underlying epitaxial
layers \cite{r9,r10,r36}. This allows different resonance wavelengths to be realized on
the same epitaxial platform, facilitating applications such as
low-threshold lasers, narrow-linewidth emitters, and highly sensitive
optical sensors.

For SP-BICs formed at the \(\Gamma\) point, corresponding to zero in-plane Bloch
wavevector and normal emission, two design conditions are commonly
imposed in guided-mode photonic-crystal slabs: 

(i) The periodic
structure is embedded in a surrounding medium with a lower refractive
index than the effective refractive index of the periodic structure,
which enables in-plane waveguiding \cite{r5,r26}. This condition ensures
the existence of guided modes that can, in general, couple to the
radiation continuum, while appropriate symmetry constraints can suppress
this coupling, giving rise to an SP-BIC. 

(ii) The period L of the refractive index modulation is chosen to be
sufficiently small so that all non-zero diffraction orders are
evanescent in the surrounding media. At the \(\Gamma\) point, this requires
\(L<\lambda/n\), where \emph{n} is the refractive index of the
surrounding medium. We refer to this requirement as the subwavelength
condition for a medium of refractive index \emph{n}.

These conditions are widely used in the design of guided-mode SP-BIC
platforms \cite{r5,r17,r26}. However, they are difficult to satisfy in
monolithic semiconductor devices formed on high-refractive-index
substrates \cite{r27}. In such structures, the periodic layer cannot
readily attain an effective refractive index exceeding that of the
substrate, as required for conventional index-guided in-plane
confinement. At the same time, the high substrate refractive index makes
the subwavelength condition more restrictive, allowing additional
diffraction orders to propagate into the substrate and thereby opening
additional radiative channels.

As a result, SP-BIC-based cavities remain technologically challenging.
In experimental realizations, periodic structures are often implemented
as air-suspended membranes \cite{r9,r28}, which are prone to mechanical
instability and collapse, thereby limiting scalability to large-area
devices. Alternatively, they are fabricated on low-refractive-index
substrates \cite{r29}, which restrict material platforms and complicate
integration with conventional wafer-based semiconductor technologies.
One notable exception is provided by photonic crystal lasers
\cite{r30,r31}, where the periodic structure is embedded within the device.
However, this approach typically requires interruption of the epitaxial
growth to define the photonic structure, followed by regrowth, which
introduces substantial fabrication complexity. An alternative approach
was recently demonstrated by our group through room-temperature
quasi-BIC lasing in a monolithic GaN platform, where a
low-refractive-index nanoporous GaN layer beneath the subwavelength
grating suppressed coupling to the high-index substrate \cite{r36}.
However, this approach still relies on conventional index-guided
confinement.

Established semiconductor technologies employ high-refractive-index
substrates such as Si, Ge, GaAs, InP, or GaSb, with refractive indices
typically exceeding 3 at infrared wavelengths, as well as GaN, with a
refractive index of approximately 2.5 at visible wavelengths.
Consequently, simultaneously satisfying the in-plane waveguiding and
subwavelength conditions discussed above is particularly challenging in
monolithic semiconductor structures.

At the same time, fully semiconductor structures fabricated directly on
bulk substrates offer key technological advantages, including
wafer-scale fabrication, high mechanical robustness, and compatibility
with electrical injection. Achieving high-\emph{Q} SP-BIC-derived resonances in
such monolithic semiconductor platforms, while relaxing the constraints
imposed by conditions (i) and (ii), remains an open challenge.
Overcoming this challenge would enable BIC-based devices to be
implemented in practical semiconductor platforms for electrically driven
coherent light sources and integrated photonic systems. Moreover, the
intrinsically open character of SP-BIC cavities, with evanescent fields
extending into the surrounding medium, enables efficient coupling to
thin material layers and surface-bound emitters, providing a versatile
platform for hybrid photonic systems \cite{r32} and nonlinear optical
functionalities \cite{r33,r34,r35}.

DBR-assisted BIC structures have been investigated experimentally by Sun
et al. \cite{r37}, where an index-guided photonic-crystal slab that itself
supports symmetry-protected BICs is combined with an underlying DBR. In
that configuration, the DBR reflects the downward radiation of the
guided resonance and introduces an additional Fabry--Pérot interference
condition. In contrast, the mechanism considered in the present work
relies on the DBR to suppress substrate-directed leakage carried by
non-zero diffraction orders, thereby eliminating the need for
conventional index-guided confinement in the periodic structure.
Building on our previous one-dimensional TE analysis \cite{r38}, we
generalize this DBR-mediated confinement mechanism to TM polarization
and to two-dimensional periodic structures, and experimentally validate
it through lasing. As a result, symmetry protection combined with
DBR-mediated confinement removes the need for conventional in-plane
index guiding and relaxes the substrate-side subwavelength constraint on
the lattice period.

For experimental validation, we implement the concept using a
one-dimensional SiO\textsubscript{2} grating on a high-refractive-index arsenide
heterostructure incorporating InGaAs quantum wells and a GaAs/AlAs DBR.
The refractive index of the periodic structure is substantially lower
than that of the underlying semiconductor platform, providing a direct
experimental test of the proposed confinement mechanism in a regime
where conventional index-guided confinement is absent. The observation 
of lasing in an SP-BIC-derived mode experimentally validates the 
proposed approach to integrating high-\emph{Q} cavities directly on semiconductor 
wafers using periodic structures with a broad range of refractive indices.

\section{Underlying design principles}\label{sec:m2}

\begin{figure}[htbp]
  \centering
  \includegraphics[width=1.000\linewidth]{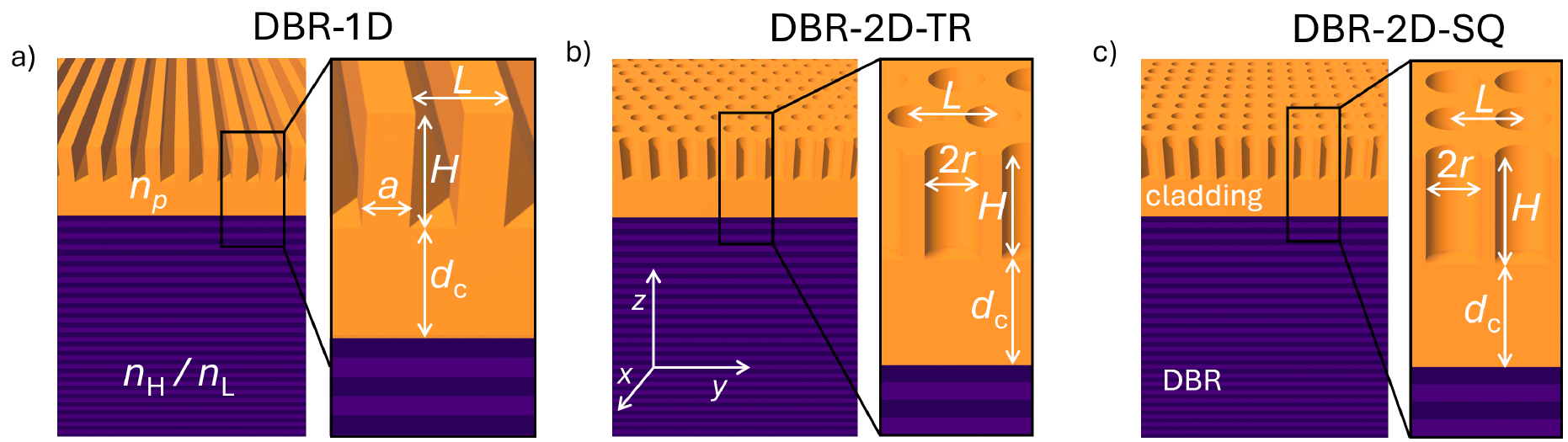}
  \caption{\textbf{Geometry of the simulated cavity configurations and
coordinate system.} Cross-sectional views of the three cavities, each
comprising a DBR (dark violet) and a periodic structure (orange), with
enlarged views of the corresponding unit cells: (a) DBR-1D,
incorporating a one-dimensional grating; (b) DBR-2D-TR, incorporating a
two-dimensional triangular lattice; and (c) DBR-2D-SQ, incorporating a
two-dimensional square lattice. The geometrical parameters are defined
as follows: period \(L\), groove/hole depth \(H\), cladding thickness
\(d_{C}\), stripe width \(a\) for the one-dimensional grating and hole
radius \(r\) for the two-dimensional lattices. The refractive indices
indicated in a) are: \(n_{P}\) for the material forming both the
periodic structure and the cladding, and \(n_{H}\) and \(n_{L}\) for the
high- and low-index DBR layers, respectively}
  \label{fig:m1}
\end{figure}

To investigate high-\emph{Q} resonances in periodic structures coupled to a
DBR, we numerically analyze the cavities shown in Fig.~\ref{fig:m1} using the
Cartesian coordinate system defined therein. The DBR-1D configuration is
used to demonstrate the formation of SP-BIC-derived resonances, while
the two-dimensional configurations are considered to examine the
extension of the DBR-mediated suppression of substrate-directed
diffraction to two-dimensional periodic structures. Three cavity
configurations are considered, each consisting of a DBR combined with a
periodic structure: a one-dimensional grating (DBR-1D), a
two-dimensional triangular lattice (DBR-2D-TR), and a two-dimensional
square lattice (DBR-2D-SQ). Throughout the paper, these abbreviations
refer to the complete cavity comprising both the periodic structure and
the underlying DBR.

All three configurations comprise a semi-infinite substrate supporting a
DBR consisting of 35 layer pairs. A periodic pattern is formed in the
top layer deposited on the DBR by etching to a depth smaller than the
layer thickness. The periodically patterned part of this layer is
hereafter referred to as the periodic structure, whereas the remaining
unetched layer between the periodic structure and the DBR is referred to
as the cladding. The superstrate is assumed to be semi-infinite air.

In the DBR-1D, the periodic structure consists of parallel rectangular
grooves extending along the \emph{x}-direction and periodically arranged along
the \(y\)-direction (Fig.~\ref{fig:m1}a). The DBR-2D-TR and DBR-2D-SQ contain
two-dimensional periodic arrays of cylindrical holes arranged in
triangular (Fig.~\ref{fig:m1}b) and square (Fig.~\ref{fig:m1}c) lattices, respectively. The
center-to-center spacing between adjacent grooves in the 1D grating and
the nearest-neighbor distance between hole centers in the two
dimensional lattices are both denoted by  \emph{L}. The groove or hole depth is
denoted by \emph{H}, while the stripe width of the 1D grating is denoted
by \emph{a} and the hole radius in the two dimensional lattices by
\emph{r}. For the one-dimensional grating, the fill factor is defined as
\emph{F} = \emph{a}/\emph{L}. The thickness of the cladding layer is
denoted by \(d_c\).

Unless otherwise specified, the refractive indices used in the
simulations are \(n_{H} = 3.48\) and \(n_{L} = 2.98\) for the high- and
low-index DBR layers, respectively, and \(n_{p} = 1.5\) for the material
of the periodic structure and the underlying cladding layer. These
values correspond to GaAs, AlAs, and SiO\textsubscript{2}, respectively in the
near-infrared spectral range. Refractive index of air above the
structure is 1 and refractive index of the substrate is \(n_{H}\). These
refractive-index values were chosen to represent the material system
used in the experimental realization described in Section~\ref{sec:m3}.

In the numerical model, we employ the plane-wave admittance method
\cite{r39}, previously validated against experimental results
\cite{r36,r40,r41}. The DBR-1D is simulated in the \(y\)--\(z\) cross-section,
assuming a plane-wave dependence of the electromagnetic field along the
\(x\)-direction, which reduces the problem to a two-dimensional formulation.
Along the \(y\)-direction, a single unit cell is modeled with periodic
boundary conditions, representing an infinitely extended one-dimensional
grating. For the DBR-2D-TR and DBR-2D-SQ a single unit cell is modeled
with periodic boundary conditions applied in both the \(x\) and \(y\)
directions, thereby reproducing an infinite two-dimensional periodic
lattice.

\subsection{DBR-1D cavity}\label{sec:m21}

In the DBR-1D cavity, we consider a mode that is antisymmetric with
respect to the mirror-symmetry plane of the grating unit cell. For \(L/\lambda < 1\), all non-zero diffraction orders are evanescent in the air
superstrate, while the zeroth-order radiative channel is suppressed by
the antisymmetry of the mode. Consequently, radiative leakage can occur
only toward the substrate.

For a given diffraction order, \(\vec{k}_t\) denotes the in-plane component of its
wavevector, with \(k_t=|\vec{k}_t|\), while the \(z\)-axis is normal to
the DBR layers. For the one-dimensional grating considered here, the
periodicity is along the \(y\)-direction, so the \(m\)-th diffraction order at
the \(\Gamma\) point has the in-plane wavevector \(\vec{k}_t^{(m)}=m(2\pi/L)\hat{y}\), with
magnitude \(k_t^{(m)}=|m|2\pi/L\).

We consider the regime in which the first diffraction order is the only
propagating order reaching the DBR and design the DBR to maximize its
reflectivity at the resonance wavelength. \ifjournalversion
\else The layer thicknesses are chosen to satisfy the quarter-wave condition for the longitudinal wavevector component of the first diffraction order, yielding\fi{}

\begin{equation}
h_{L,H} = \frac{1}{4}\left\lbrack \left( \frac{n_{L,H}}{\lambda} \right)^{2}-\left( \frac{1}{L} \right)^{2} \right\rbrack^{- 1/2}
\label{eq:m1}
\end{equation}

where \(h_{H}\) and \(h_{L}\) are the thicknesses of the DBR layers with
refractive indices \(n_{H}\) and \(n_{L}\), respectively. TE and TM
polarizations are defined with respect to the plane spanned by \(\vec{k}_t\) and
the \(z\)-axis. For the present one-dimensional geometry, TE polarization
has the electric field along the grating stripes (\(x\)-axis), whereas TM
polarization has the magnetic field along the \(x\)-axis. In two-dimensional
periodic structures, the cavity modes are generally hybrid, although
each diffraction-order component can still be decomposed into TE and TM
contributions according to the same definition.

\begin{figure}[htbp]
  \centering
  \includegraphics[width=1.000\linewidth]{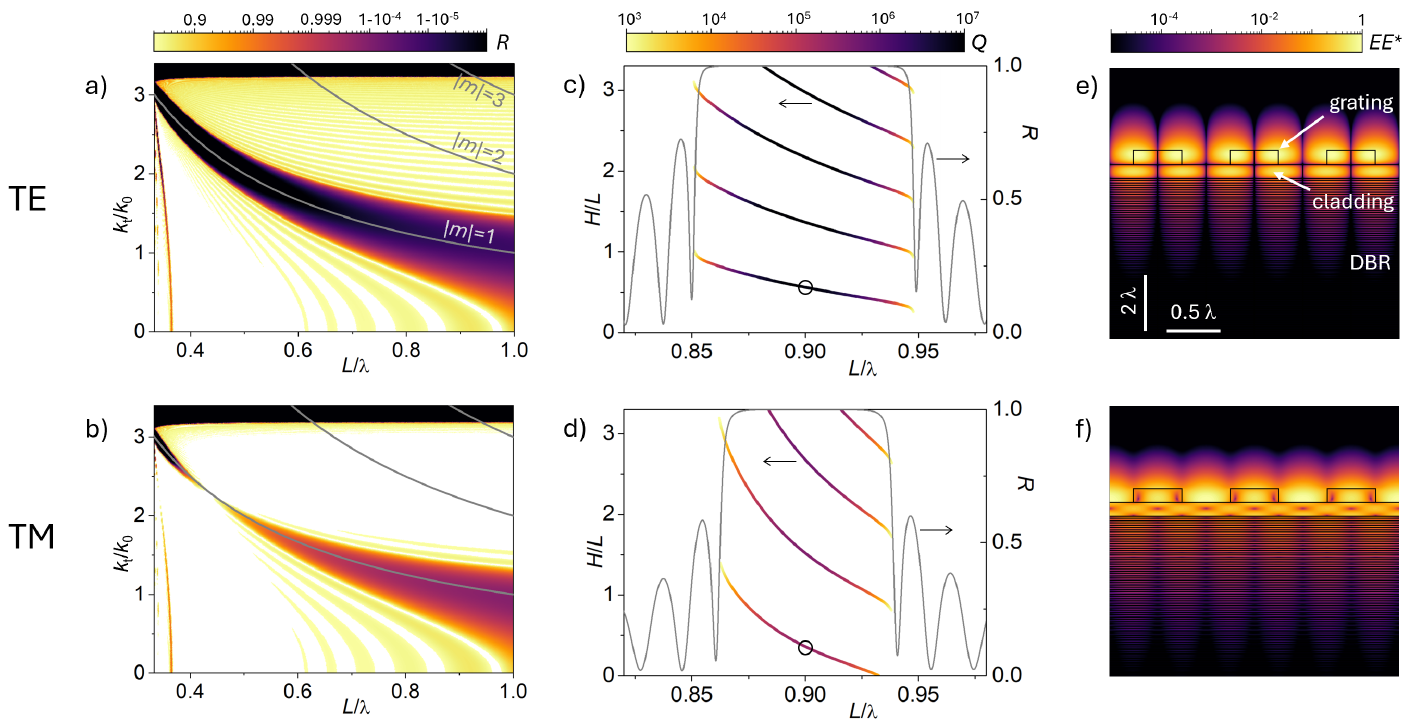}
  \caption{\textbf{Formation of high-\emph{Q} modes in the DBR-1D cavity}.
DBR reflectivity maps for (a) TE and (b) TM polarizations, with a common
color bar shown above the panels, as a function of the normalized
magnitude of the in-plane wavevector \(k_t/k_0\) and the normalized inverse
wavelength \(L/\lambda\); gray lines indicate successive diffraction orders that
can propagate in the DBR. Quality factor \emph{Q} of the cavity modes for c) TE
and d) TM polarizations, with a common color bar shown above the panels,
as a function of the normalized groove depth H/L (left axis) and \(L/\lambda\);
the gray line shows the DBR reflectivity for the first diffraction order
(right axis). Electric-field intensity (\(|E|^2\))
distributions in the y--z cross-section of the DBR-1D for e) TE and f)
TM polarizations, with a common color bar shown above the panels,
illustrating mode localization within the periodic structure. The
structural and modal parameters are: \(L/\lambda = 0.9\),
\(H/L = 0.56\), \(F = 0.5\), \(Q = 8.4 \times 10^{6}\) for TE
polarization; \(L/\lambda = 0.9\), \(H/L = 0.38\), \(F=0.5\), \(Q=2.3\times10^5\) for TM
polarization.}
  \label{fig:m2}
\end{figure}

Figures~\ref{fig:m2}a and \ref{fig:m2}b show color maps of the DBR reflectivity for TE and TM
polarizations, respectively, as a function of the normalized in-plane
wavevector \(k_t/k_0\) and the normalized grating period \(L/\lambda\), calculated using
the refractive-index values specified above and the DBR layer
thicknesses given by Eq. \eqref{eq:m1}. The grey lines represent the
corresponding relations for successive diffraction orders
\(|m|\). The results show that the DBR provides
near-unity reflectivity for the first diffraction order
(\(|m|=1\)) for TE polarization. For TM
polarization, the reflectivity is slightly lower over most of the
considered parameter range and decreases sharply near the Brewster
condition, which occurs at \(k_t/k_0 \approx 2.26\) for the refractive indices of
the DBR. In both polarizations, higher diffraction orders
(\(|m|\ge 2\)) are only weakly reflected within the
considered parameter range. For both polarizations, diffraction
components with \(k_t/k_0 \gtrsim 3.1\) enter the total-internal-reflection regime
and can no longer enter the DBR as propagating waves. This regime is
represented by the black area in Figs.~\ref{fig:m2}a and \ref{fig:m2}b.

Figures~\ref{fig:m2}c and \ref{fig:m2}d present color maps of the quality factors of the
resonant modes in the DBR-1D cavity as a function of the groove depth
\(H/L\), for a fixed fill factor \(F = 0.5\) and a cladding layer
thickness \(d_{C}/\lambda = 0.5\), for TE and TM polarizations,
respectively. The resonant modes form distinct dispersion branches as
the groove depth \emph{H} is varied.

The DBR was designed to maximize the normalized grating period
\(L/\lambda\) while ensuring that the entire DBR stopband (grey lines
and the right axis in Figs.~\ref{fig:m2}c,d) remains within the subwavelength
regime (\(\lambda > L\)). Under these design constraints, the DBR is
optimized for \(L/\lambda = 0.9\), yielding normalized layer thicknesses
of \(h_{H}/L = 7.83 \times 10^{- 2}\), and
\(h_{L}/L = 9.28 \times 10^{- 2}\).

The results shown in Figs.~\ref{fig:m2}c and \ref{fig:m2}d demonstrate that extremely high
quality factors can be achieved within the spectral bandwidth of the DBR
stopband. In this range, the high-\emph{Q} resonances result from the combined
action of symmetry protection, which suppresses coupling to the
zeroth-order radiation channel in the air superstrate, and high DBR
reflectivity, which strongly suppresses substrate-directed leakage
through the first diffraction order. The resulting resonances therefore
retain the defining symmetry-protected character of an SP-BIC, while the
DBR suppresses the substrate-directed diffraction channel that would
otherwise prevent BIC formation on a high-index substrate.

The high-\emph{Q} resonances remain robust against variations in the grating
parameters, indicating that their existence does not rely on precise
geometric tuning. The lower \emph{Q}-factors of the TM modes (Fig.~\ref{fig:m2}d) result
from the lower DBR reflectivity for TM polarization at the \(k_t\) values
corresponding to the first diffraction order, as seen in Fig.~\ref{fig:m2}b.

A further important feature of the DBR-1D cavity is that extremely
high-\emph{Q} modes are formed even though the periodic structure does not
satisfy the conventional condition for index-guided in-plane
confinement, in which the effective refractive index of the
mode-supporting region exceeds that of the surrounding media \cite{r5,r26}.
Figures~\ref{fig:m2}e and \ref{fig:m2}f show the field distributions in the \(y\)--\(z\) plane of the
modes marked by black circles on the lowest dispersion branches in Figs.~\ref{fig:m2}c and \ref{fig:m2}d. The electromagnetic energy is predominantly localized within
the grating and cladding region, despite its refractive index being
lower than that of the underlying DBR. The field distributions
correspond to representative modes on the branches occurring at the
smallest groove depths \emph{H}, as indicated by the black circles in
Figs.~\ref{fig:m2}c and \ref{fig:m2}d. The branches occurring at larger \emph{H} correspond to
modes with an increasing number of field nodes along the \(z\)-direction
within the periodic structure.

Two aspects of the cavity design require additional consideration.
Leakage through higher diffraction orders can be suppressed by the
cladding layer when the corresponding diffraction components are
evanescent within it. For a sufficiently thick cladding layer, these
evanescent fields decay before reaching the DBR, thereby suppressing the
associated radiative leakage channels{}.

The second diffraction order (\(|m|=2\)) enters the
total-internal-reflection regime (\(k_t/k_0 \gtrsim 3.1\)) for \(L/\lambda < 0.621\)
and therefore cannot enter the DBR as a propagating wave. The same
applies to all higher diffraction orders. Consequently, only the first
diffraction order remains available as a propagating substrate-directed
channel and is efficiently reflected by the DBR. The cladding is
therefore not required to filter higher orders and may have an arbitrary
refractive index or be omitted entirely, enabling monolithic
all-semiconductor implementations{}.

Overall, the analysis of the DBR-1D cavity shows that, unlike in
conventional 1D BIC structures \cite{Glowadzka2021}, the substrate-side
subwavelength condition \(L/\lambda<1/n_S\),
where \(n_S\) is the substrate refractive index, is
not required to preserve the symmetry-protected character of the mode.
Here, substrate-directed leakage through the relevant propagating
diffraction order is suppressed by the DBR, while higher diffraction
orders can additionally be filtered by the cladding layer. Consequently,
the substrate refractive index no longer imposes the conventional
condition \(L/\lambda<1/n_S\); instead, the accessible
grating-period range is limited by the air-side condition \(L/\lambda < 1\) and by the requirement that the second and higher
substrate-directed diffraction orders are either evanescent before
reaching the DBR or fall within its high-reflectivity range.

\subsection{DBR-2D cavities}\label{sec:m22}

The principles of resonant-cavity formation discussed above can be
extended to a broad class of two-dimensional periodic structures. In the
following, we consider representative configurations based on a
triangular lattice (DBR-2D-TR) (Fig.~\ref{fig:m1}b) and a square lattice
(DBR-2D-SQ) (Fig.~\ref{fig:m1}c), both formed by periodic arrays of circular holes.
In general, the hole shape within the unit cell is not restricted to a
circle, provided that the symmetry responsible for protection at the \(\Gamma\)
point is preserved.

\begin{figure}[htbp]
  \centering
  \includegraphics[width=1.000\linewidth]{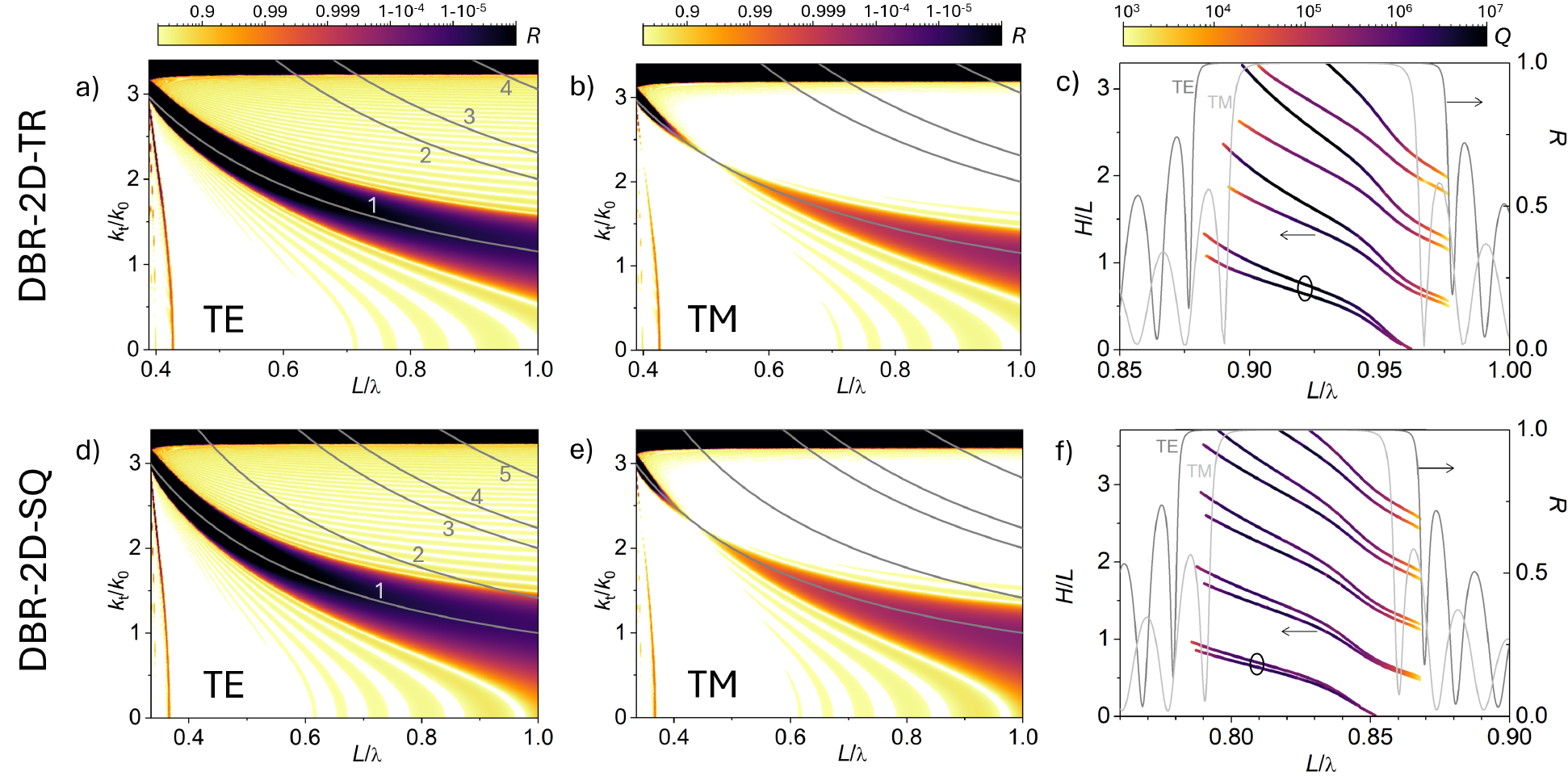}
  \caption{\textbf{Formation of high-\emph{Q} modes in the DBR-2D-TR and DBR-2D-SQ
cavities.} DBR reflectivity maps for TE (a, d) and TM (b, e)
polarisations, with a common color bar shown above the panels, as a
function of the normalized magnitude of the in-plane wavevector \(k_t/k_0\)
and the normalized inverse wavelength \(L/\lambda\). The DBR layer thicknesses in
a), b) and d), e) are optimized for the diffraction order with the
smallest non-zero \(k_t\) generated by the triangular and square lattices,
respectively. Gray lines indicate successive diffraction orders of the
triangular lattice in a), b) and the square lattice in d), e); the
corresponding value of index \emph{M} is indicated on each curve.
Quality factor \emph{Q} of the cavity modes in (c) DBR-2D-TR and (f) DBR-2D-SQ,
with a common color bar shown above the panels, as a function of the
normalized hole depth H/L (left axis) and \(L/\lambda\). The dark-gray and
light-gray lines show the DBR reflectivity for the TE and TM components,
respectively, of the diffraction order (\emph{M} = 1), corresponding to
\(k_t=4\pi/(\sqrt{3}L)\) in c) and \(k_t=2\pi/L\) in f) (right axis).}
  \label{fig:m3}
\end{figure}

In two-dimensional periodic structures, the in-plane wavevectors of the
diffraction components are determined by the reciprocal-lattice vectors.
Reciprocal-lattice vectors having the same magnitude \(k_t\) are grouped into
diffraction orders labeled by \(M\), with \(M\) = 1 denoting the smallest
non-zero value of \(k_t\) and successive values of \(M\) corresponding to
progressively larger \(k_t\). For the triangular and square lattices
considered here, \emph{M} = 1 is characterized by \(k_t=4\pi/(\sqrt{3}L)\) and \(k_t=2\pi/L\), respectively. The DBR is designed to maximize the reflectivity for
the \emph{M} = 1 diffraction components at the resonance wavelength, while
higher diffraction orders (\emph{M} \textgreater{} 1) may provide additional
substrate-directed leakage channels if they propagate through the
cladding.

\ifjournalversion
\else Applying the same quarter-wave condition to the diffraction
components corresponding to \(M=1\) in each lattice gives the DBR layer thicknesses\fi{}

\begin{equation}
h_{L,H} = \frac{1}{4}\left\lbrack \left( \frac{n_{L,H}}{\lambda} \right)^{2} - \left( \frac{2}{\sqrt{3}L} \right)^{2} \right\rbrack^{- \frac{1}{2}}
\label{eq:m2}
\end{equation}

for the triangular lattice, and

\begin{equation}
h_{L,H} = \frac{1}{4}\left\lbrack \left( \frac{n_{L,H}}{\lambda} \right)^{2} - \left( \frac{1}{L} \right)^{2} \right\rbrack^{- \frac{1}{2}}
\label{eq:m3}
\end{equation}

for the square lattice.

Figures~\ref{fig:m3}a, \ref{fig:m3}b, \ref{fig:m3}d, and \ref{fig:m3}e show the DBR reflectivity calculated using
layer thicknesses given by Eqs. \eqref{eq:m2} and \eqref{eq:m3} together with the \(k_t\) values
corresponding to the successive diffraction orders generated by the two
lattices. The spacing between successive diffraction orders differs
substantially for the triangular and square lattices.

In the case of the square lattice, the separation in \(k_t\) between \(M\) = 1
and \(M\) = 2 is smaller than for the triangular lattice. Consequently, the
range of cladding refractive indices for which the \emph{M} = 1 diffraction
components remain propagating while the \emph{M} = 2 components are evanescent
is narrower. The DBR-2D-SQ cavity should therefore be designed either
with a cladding refractive index that suppresses the \emph{M} = 2 diffraction
components or with a DBR providing high reflectivity for both the \emph{M} = 1
and \emph{M} = 2 diffraction orders.

Furthermore, Figs.~\ref{fig:m3}a and \ref{fig:m3}b show that, for the DBR-2D-TR cavity and \(L/\lambda < 0.621\), all higher diffraction orders (\emph{M} \(\ge\) 2) are evanescent
in the low-index DBR layers and therefore cannot form propagating
leakage channels through the DBR. In the range \(0.391<L/\lambda<0.621\), the \emph{M} = 1 diffraction components remain the only
propagating channels, whereas for \(L/\lambda < 0.391\) they also become
evanescent. Consequently, throughout the range \(L/\lambda < 0.621\),
the cladding layer is not required for filtering higher diffraction
orders, enabling, as in the DBR-1D cavity, fully monolithic
semiconductor implementations.

Figures~\ref{fig:m3}c and \ref{fig:m3}f show the modal dispersion in the DBR-2D-TR and
DBR-2D-SQ cavities as a function of the normalized inverse wavelength
\(L/\lambda\ \) and the normalized hole depth \(H/L\), with the quality
factor represented by the color scale. The DBRs in DBR-2D-TR and
DBR-2D-SQ cavities are designed for \(L/\lambda = 0.92\) and \(0.82\),
respectively. In both configurations the normalized hole diameter is
fixed at \(2r/L = 0.5\).

\begin{figure}[htbp]
  \centering
  \includegraphics[width=1.000\linewidth]{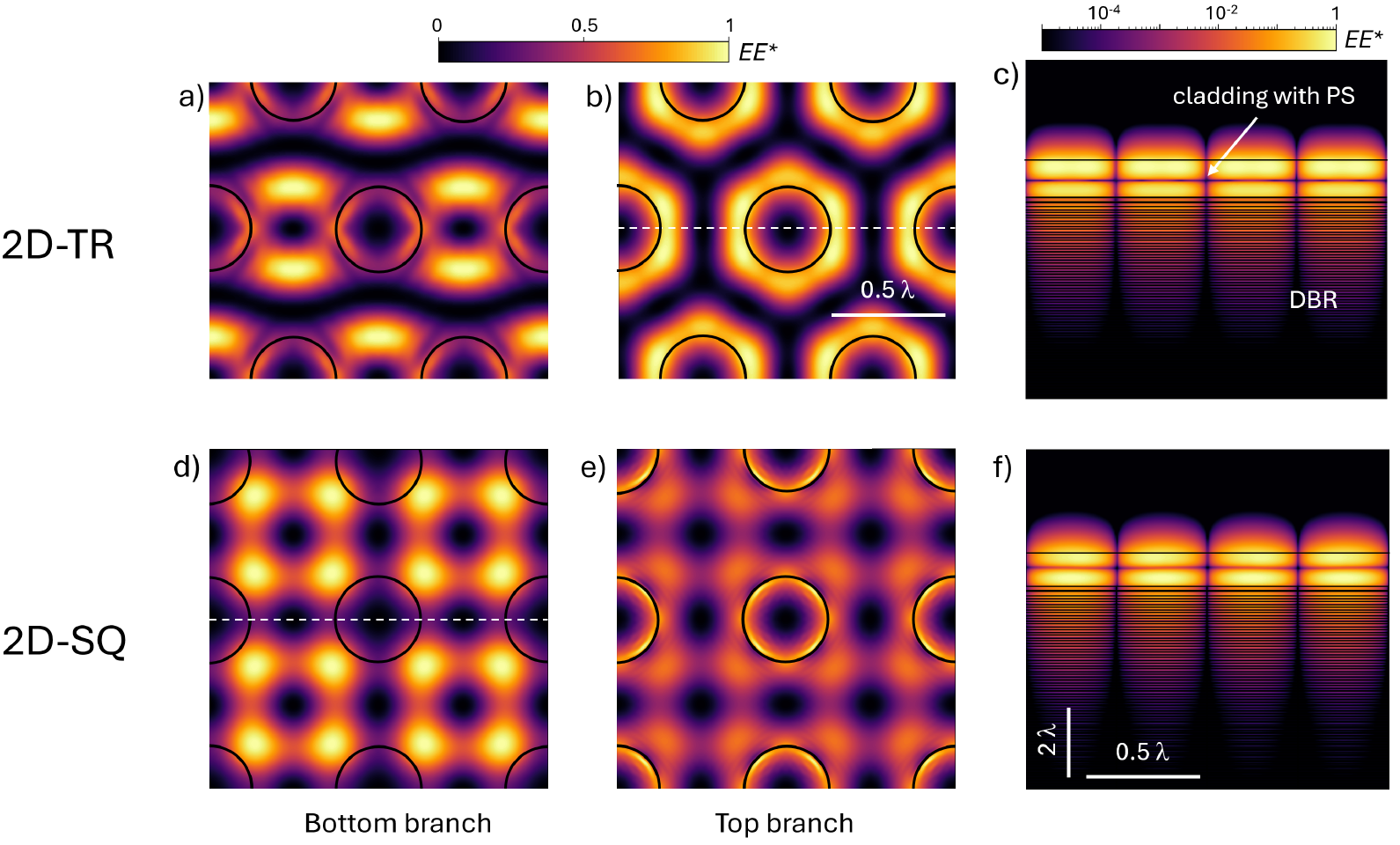}
  \caption{\textbf{Spatial light intensity distributions in DBR-2D-TR and
DBR-2D-SQ}. Electric-field intensity (\(|E|^2\)) distributions
in the \(x\)--\(y\) plane within the cladding layer for a), b) DBR-2D-TR and d), e) DBR-2D-SQ. Light-intensity (\(|E|^2\))
distributions in the \(y\)--\(z\) cross-section for c) DBR-2D-TR and f)
DBR-2D-SQ, taken at the positions indicated by the white dashed lines in
b) and d), respectively. Panels a), b), d), e) share a common color
scale, as do panels c), f), with the corresponding color bars shown
above the panels. The lower and upper mode branches correspond to the
dispersion curves indicated by the ellipses in Figs.~\ref{fig:m3}c and \ref{fig:m3}f. The
structural and modal parameters are: for 2D-TR, a)
\(L/\lambda = 0.92\), \(H/L = 0.66\), \(2r/L = 0.5\),
\(Q = 7.3 \times 10^{6}\); b) \(L/\lambda = 0.92\), \(H/L = 0.74\),
\(2r/L = 0.5\), \(Q = 7.8 \times 10^{6}\); for 2D-SQ, d)
\(L/\lambda = 0.81\), \(H/L = 0.56\), \(2r/L = 0.5\),
\(Q = 2.6 \times 10^{6}\); e) \(L/\lambda = 0.82\), \(H/L = 0.73\),
\(2r/L = 0.5\), \(Q = 1.2 \times 10^{6}\)}
  \label{fig:m4}
\end{figure}

As in the DBR-1D cavity, high-\emph{Q} resonances occur at the \(\Gamma\) point within
the spectral range in which the relevant diffraction orders overlap the
high-reflectivity band of the DBR. Their high \emph{Q} is consistent with
suppression of the normally radiating zeroth-order channel by the mode
symmetry, while the DBR suppresses substrate-directed leakage through
the non-zero diffraction orders. Outside this range, the modes
experience strong radiative leakage and their \emph{Q}-factors decrease well
below 1000. Due to their low \emph{Q}-factors and weak confinement, these modes
are difficult to reliably identify using the numerical eigenmode solver
and are therefore not shown in Fig.~\ref{fig:m3}. In both DBR-2D-TR and DBR-2D-SQ,
the high-\emph{Q} modes occur in pairs on adjacent upper and lower dispersion
branches. In DBR-2D-TR, the upper branch exhibits a higher \emph{Q}-factor than
the lower branch, whereas the opposite behavior is observed in
DBR-2D-SQ. The \(x\)--\(y\) intensity distributions of the modes marked by
ellipses on the upper and lower branches in Figs.~\ref{fig:m3}c and \ref{fig:m3}f are shown in
Figs.~\ref{fig:m4}a, \ref{fig:m4}b, \ref{fig:m4}d, and \ref{fig:m4}e. In both configurations, the modes have a
hybrid polarization character rather than a single well-defined
polarization. The corresponding \(y\)--\(z\) field distributions, shown in Figs.~\ref{fig:m4}c and \ref{fig:m4}f, closely resemble those obtained for the DBR-1D cavity.

The difference in \emph{Q}-factors between the upper and lower branches can be
qualitatively understood in terms of their different TE and TM
contributions. The larger \(E_z\) contribution observed in
the field distributions is consistent with a stronger TM-like character
of the relevant diffraction components. Since the DBR reflectivity for
TM components is lower than for TE components over the relevant \(k_t\)
range, this trend is consistent with the lower \emph{Q}-factor of the lower
branch in DBR-2D-TR and of the upper branch in DBR-2D-SQ.

In this section, we have shown by numerical simulations that coupling
two-dimensional periodic structures to a suitably designed DBR enables
very high-\emph{Q} resonance at the \(\Gamma\)-point without requiring conventional
index-guided in-plane confinement. Their behavior is consistent with
symmetry-protected suppression of the zeroth-order radiation channel
combined with DBR-mediated suppression of substrate-directed leakage
through the relevant non-zero diffraction orders. These resonances occur
when the relevant substrate-directed diffraction components fall within
the high-reflectivity band of the DBR, thereby strongly suppressing
radiative leakage toward the substrate. The same cavity-confinement
mechanism applies to both one- and two-dimensional periodic structures.

From a technological perspective, the DBR-1D configuration offers the
highest fabrication tolerance among the structures considered here, as
the high-\emph{Q} resonance persists over a broad range of grating parameters.
In addition, the simpler geometry of the one-dimensional grating enables
more accurate fabrication than in the case of two-dimensional periodic
structures. For these reasons, we select the DBR-1D configuration as a
representative and technologically straightforward platform for the
first experimental validation of the proposed cavity concept in the
following sections.

\section{\texorpdfstring{Adaptation of the DBR-1D cavity for BIC lasing\\in a semiconductor-wafer platform}{Adaptation of the DBR-1D cavity for BIC lasing in a semiconductor-wafer platform}}\label{sec:m3}

To experimentally validate the DBR-1D cavity concept and demonstrate its
compatibility with established semiconductor wafer technologies, we
employ an arsenide heterostructure based on the conventional material
design of near-infrared vertical-cavity surface-emitting lasers
(VCSELs), comprising a DBR and an active region, and integrate a
one-dimensional SiO\textsubscript{2} grating on its surface. This material configuration
was deliberately chosen to demonstrate high-\emph{Q} confinement in a regime
where the refractive index of the periodic structure is substantially
lower than that of the underlying semiconductor platform. The resulting device is hereafter
referred to as a DBR-enabled BIC laser (DBR-BIC laser). 

The semiconductor heterostructure consists of a DBR formed by 35
GaAs/AlAs pairs with nominal layer thicknesses of 70.8 nm and 83.8 nm,
respectively. Above the DBR, the semiconductor cavity comprises two
124.8-nm-thick GaAs layers enclosing the active region, which consists
of two 8.1-nm-thick InGaAs quantum wells separated by a 10.6-nm-thick
GaAs barrier. The semiconductor region between the DBR and the SiO\textsubscript{2}
layer is designed to have an optical thickness of one wavelength for the
first diffraction order. On top of the semiconductor heterostructure, an
880-nm-thick SiO\textsubscript{2} layer is deposited, in which the one-dimensional
grating is formed. Using the notation introduced in Fig.~\ref{fig:m1}a, the nominal
grating parameters are \(L = 910\,\text{nm}\), \(F = 0.5\),
\(H = 440\,\text{nm}\), and \(d_{c} = 440\,\text{nm}\).

In this implementation, the quantum wells are located below the region of strongest field localization and couple to the resonant mode primarily through the first diffraction order penetrating into the semiconductor structure. The present configuration is therefore intended to validate the proposed confinement mechanism rather than to maximize laser performance. A stronger gain–mode overlap could be achieved in future implementations by placing the active region within the cladding layer or the periodic structure itself.

\begin{figure}[htbp]
  \centering
  \includegraphics[width=1.000\linewidth]{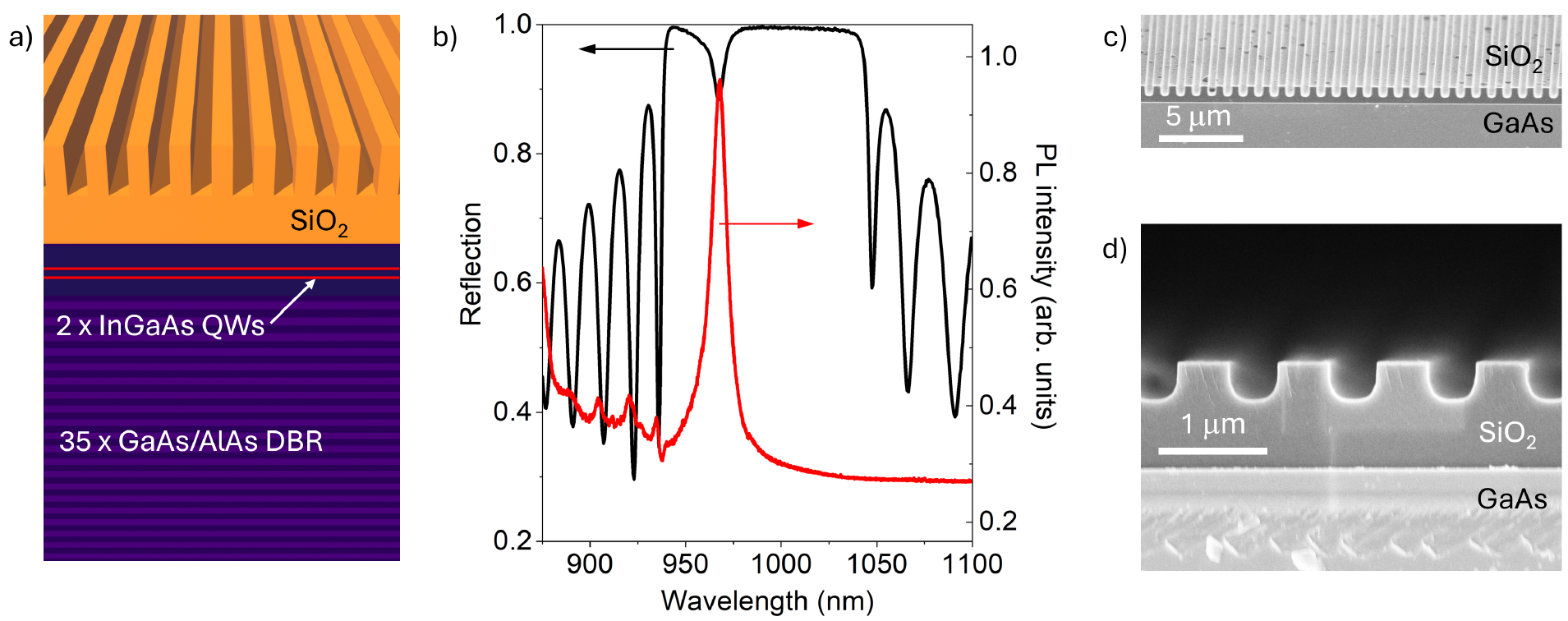}
  \caption{\textbf{Design, optical properties, and scanning electron
microscopy (SEM) images of the fabricated DBR-BIC laser.} a) Schematic
cross-sectional view of the DBR-BIC laser, comprising a 35-pair
GaAs/AlAs DBR, two InGaAs quantum wells (QWs) embedded between GaAs
layers, and a one-dimensional periodic grating etched into the SiO\textsubscript{2}
layer. b) Measured normal-incidence reflectivity spectrum of the
semiconductor heterostructure (black) and room-temperature
photoluminescence spectrum collected perpendicular to the wafer surface
(red), both recorded from the semiconductor heterostructure without the
SiO\textsubscript{2} grating. c), d) SEM images of the representative SiO\textsubscript{2} grating
fabricated using the same process at different magnifications.}
  \label{fig:m5}
\end{figure}

The heterostructure described above was grown by molecular beam epitaxy
on a GaAs wafer. At room temperature, its photoluminescence spectrum is
centered at approximately 970 nm, while the normal-incidence
reflectivity plateau is centered at approximately 1000 nm, as shown in
Fig.~\ref{fig:m5}b. Because, in the DBR-BIC laser, the first diffraction-order
component is incident on the DBR at non-zero \(k_t\), the corresponding
high-reflectivity band is shifted toward shorter wavelengths relative to
the normal-incidence stopband.

An 880-nm-thick SiO\textsubscript{2} layer was subsequently deposited by plasma-enhanced
chemical vapor deposition (PECVD) at 300 \(^{\circ}\) C. Electron-beam lithography
(EBL) was employed to define the periodic structures in a spin-coated
AR-P 6200.18 electron-beam resist on top of the SiO\textsubscript{2} layer. After
development of the resist, the exposed regions of SiO\textsubscript{2} were etched to a
depth of 380 nm by reactive ion etching (RIE) using a CHF\textsubscript{3}/CF\textsubscript{4} gas
mixture. This process provided highly anisotropic pattern transfer with
smooth vertical sidewalls, as shown in Figs.~\ref{fig:m5}c and \ref{fig:m5}d. A \(10\times10\) array
of one-dimensional gratings was fabricated, each grating having a square
footprint of \(50\times50\,\mu\mathrm{m}^2\). The grating period \emph{L} was varied from 902 to
920 nm along the columns of the array, while the groove width was varied
from 420 to 520 nm along the rows{}. Consequently, the fill factor \emph{F}
varies across the array. {}

\section{Lasing characteristics of the DBR-BIC laser}\label{sec:m4}

\begin{figure}[htbp]
  \centering
  \includegraphics[width=1.000\linewidth]{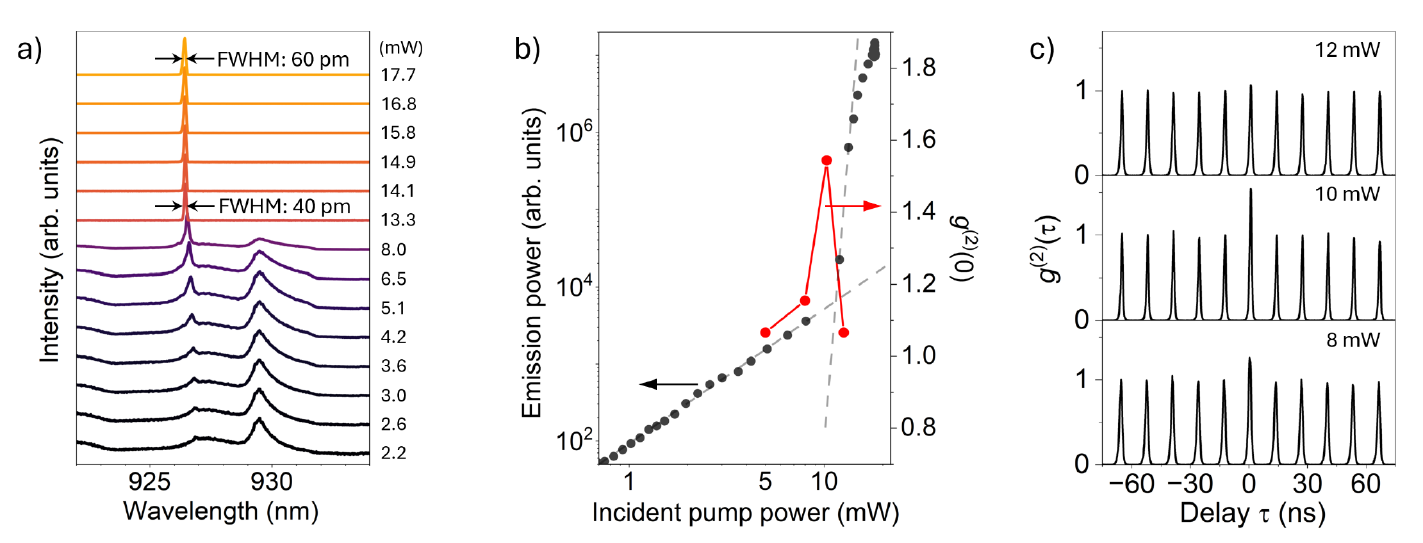}
  \caption{\textbf{Lasing characteristics of the DBR-BIC laser.} a)
Emission spectra recorded at increasing pump powers, as indicated by the
labels on the right. b) Intensity (black dots, left axis) and a value of 
the second-order correlation function at zero-delay \(g^{(2)}(0)\) (red dots, right
axis) of the emission of the antisymmetric mode as a function of pump power. The dashed
grey lines indicate linear fits to the emission power below and above
the lasing threshold. c) A normalized histogram showing second-order correlation function \(g^{(2)}(\tau)\)
measured at three representative pump powers: 8 mW (below threshold), 10
mW (near threshold), and 12 mW (above threshold).}
  \label{fig:m6}
\end{figure}

{}The sample was placed inside a closed-cycle cryostat and
cooled down to 10 K. The microscope objective (NA = 0.7) focused the
excitation beam to a 10-\(\mu\mathrm{m}\) spot on the sample surface and collected the
emerging signal. Figure~\ref{fig:m6}a presents the pump-power-dependent emission
characteristics under excitation by 750-nm pulses delivered by a Mira
Seed operating at a repetition rate of 75.76 MHz. A pronounced nonlinear
transition, accompanied by an abrupt increase in the slope of the
light--light (L--L) curve (black points in Fig.~\ref{fig:m6}b) at approximately 10
mW (corresponding to average power density of 14 kW/cm\textsuperscript{2}) is
observed. This behavior indicates the onset of stimulated emission. The
lasing threshold is determined from the intersection of the linear fits
to the below- and above-threshold regions of the L--L curve, shown by
the dashed lines in Fig.~\ref{fig:m6}b.

Below the threshold, where spontaneous emission dominates, two distinct
emission peaks are observed (Fig.~\ref{fig:m6}a) in the spectrum, corresponding to
the symmetric (longer-wavelength) and antisymmetric (shorter-wavelength)
modes. The transitions were fitted with Lorentzian functions to
determine their spectral parameters. The symmetric mode exhibits a
relatively low \emph{Q}-factor, as indicated by its broad full width at half
maximum (FWHM \textgreater{} 1 nm), and couples more efficiently to the
radiative continuum, resulting in a stronger emission below the lasing threshold. In
contrast, the antisymmetric mode is characterized by a significantly
narrower linewidth and a smaller intensity, consistent with its higher
\emph{Q}-factor. The linewidth of the antisymmetric mode is approximately 0.4
nm at low excitation powers and progressively narrows with increasing
pump power, reaching a minimum of approximately 40 pm near the
lasing threshold. Above threshold, the linewidth slightly broadens to
approximately 60 pm{}. The minimum measured linewidth approaches the
spectral resolution of the setup. Since no correction for instrumental
broadening was applied, the reported linewidth should be regarded as an
upper bound on the actual emission linewidth.

\begin{figure}[htbp]
  \centering
  \includegraphics[width=0.75\linewidth]{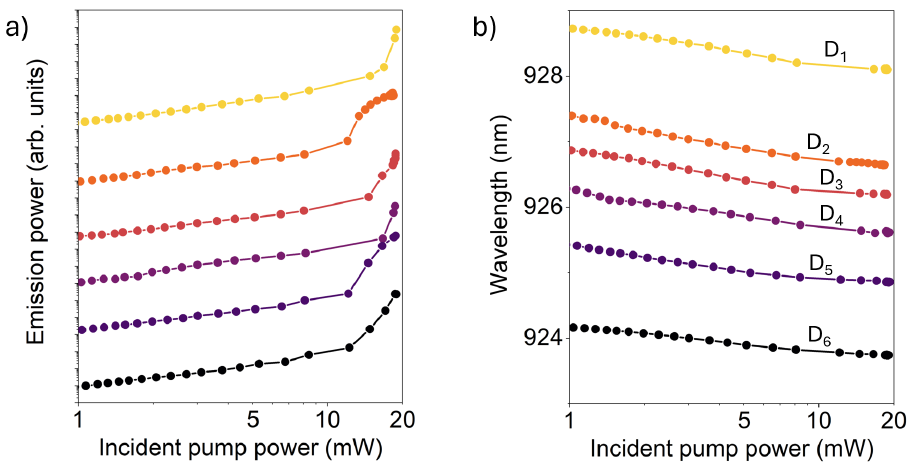}
  \caption{\textbf{Lasing characteristics and wavelength tuning of the DBR-BIC laser.} a)
Light--light (L--L) characteristics, showing the emission power as a
function of the incident pump power. b) Corresponding lasing wavelengths
as a function of incident pump power. Each device is represented by the
same color in both panels.{}}
  \label{fig:m7}
\end{figure}

The emission wavelength of the antisymmetric mode shifts nearly linearly
from 927.5 nm to 927.1 nm as the pump power approaches the lasing
threshold (see Fig.~\ref{fig:m7}b, structure \(D_2\)). This blueshift is
consistent with a carrier-induced reduction of the effective refractive
index, which shifts the cavity resonance toward shorter wavelengths. The
experimentally observed lasing wavelength is consistent with the
calculated resonance wavelength of the DBR-BIC cavity at 10 K{}.

Importantly, the underlying DBR-BIC cavity concept is not fundamentally
restricted to cryogenic operation and can, in principle, be extended to
room-temperature implementations through appropriate optimization of the
active region and cavity design. The pronounced linewidth narrowing of
the antisymmetric mode, together with the nonlinear increase in the L--L
curve, provides clear evidence that the optical gain becomes
sufficient to overcome the cavity losses, leading to the onset of
stimulated emission. At excitation powers below 0.1 mW, the measured
linewidth{} corresponds to a
quality factor \emph{Q} = \(E/\Delta E\) of approximately \(1.3\times 10^{3}\). This value
includes absorption losses in the InGaAs quantum wells and therefore
underestimates the \emph{Q}-factor of the corresponding loss-free cavity. Near
the lasing threshold, the linewidth decreases to approximately 40 pm,
corresponding to \(E/\Delta E\) \(\approx\) \(2.4\times 10^{4}\). We note that this value
reflects the spectral narrowing of the laser emission and should not be
interpreted as the passive cavity \emph{Q}-factor.

After passing through \emph{k}-space imaging optics
the emission was spectrally and angularly selected by the spectrometer
and directed to a Hanbury Brown and Twiss (HBT) setup.
Figure~\ref{fig:m6}c shows the measured second-order photon correlation function
\(g^{(2)}(\tau)\)
for the antisymmetric lasing mode at three
representative pump powers. As expected for a pulse-excitated emission, the histogram consists of a train maxima, separated by the period of the excitation.

For stationary emission, the normalized intensity correlation is defined as
\(g^{(2)}(\tau) = \frac{\langle I(t)I(t+\tau)\rangle}{\langle I(t)\rangle^{2}}\), where the delay $\tau$ represents time distance between the first and the second photon in a correlated pair.
The intensity of the central peak \(g^{(2)}(0)\) shown with red dots in Fig.~\ref{fig:m6}b) reveals a clear maximum at the threshold value of the excitation power. For an ideal single-mode
laser, the transition from spontaneous to coherent emission is
accompanied by a change in photon statistics from thermal, with \(g^{(2)}(0)\)
= 2, toward Poissonian statistics, with \(g^{(2)}(0)\) = 1.

In our measurements, \(g^{(2)}(0)\) remains close to 1 at low pump powers,
increases to approximately 1.6 in the vicinity of the lasing threshold,
and subsequently decreases to approximately 1.3 above threshold. The
reduced value observed at low pump powers can be attributed to the
limited temporal resolution of the detection system relative to the
short coherence time of the spontaneous emission, which suppresses the
experimentally resolved photon bunching \cite{r42,r43}. The increase in
\(g^{(2)}(0)\) near threshold reveals enhanced photon bunching and intensity
fluctuations in the transition region, while its subsequent reduction at
higher pump powers indicates the evolution toward coherent laser
emission. The value of \(g^{(2)}(0)\) remaining above unity above the lasing
threshold is consistent with the gradual transition toward coherent
emission, in agreement with previous studies of micro- and nanolasers
\cite{r44}.

{}

Figure~\ref{fig:m7}a presents the L--L characteristics and Fig.~\ref{fig:m7}b lasing
wavelengths for six representative structures (\(D_1\) --
\(D_6\)) designed and fabricated with different grating
periods \emph{L} and stripe width \emph{a}{}.
Structure \(D_2\) is the device characterized in detail in Fig.~\ref{fig:m6}. Lasing is
observed over a wavelength range of approximately 5 nm, with the
emission wavelength tuned by the grating parameters. This result
demonstrates that the lasing wavelength of the DBR-BIC laser can be
controlled through the geometry of the periodic structure while
retaining the same underlying epitaxial design. The observed variations
in lasing threshold are likely caused primarily by fabrication-induced
nonuniformities in the grating geometry, which may affect both the
cavity \emph{Q}-factor and the spatial overlap of the optical mode with the
quantum wells.

\section{Conclusions}\label{sec:m5}

We have demonstrated a new approach to realizing high-\emph{Q} optical cavities
based on SP-BIC-derived resonances on a semiconductor wafer platform. By
combining a periodic structure with a suitably designed distributed
Bragg reflector (DBR), we show that high-\emph{Q} resonances can be formed
without requiring conventional index-guided in-plane confinement. In
addition, the substrate refractive index no longer imposes the
conventional subwavelength limit on the period of the periodic
structure; instead, the accessible period range is determined by the
superstrate condition together with the requirement that second and
higher substrate-directed diffraction orders are either evanescent or
efficiently reflected by the DBR.

The optical confinement mechanism results from the combined action of
symmetry protection and the high reflectivity of the DBR: symmetry
suppresses coupling to the zeroth-order radiation channel, while the DBR
suppresses substrate-directed leakage through the relevant propagating
diffraction components. Numerical simulations demonstrate that this
mechanism applies to both one- and two-dimensional periodic structures
over broad ranges of geometrical parameters.

Importantly, the proposed concept does not require the introduction of a
lower-index region to restore conventional in-plane guiding; instead,
substrate-directed diffraction is suppressed by the DBR, thereby
relaxing both the index-guiding and substrate-dependent subwavelength
constraints. Remarkably, the optical field remains strongly localized 
within the periodic structure and the adjacent cladding layer, even 
when their refractive indices are substantially lower than that of 
the underlying semiconductor platform.

For experimental validation, we choose a particularly non-conventional
material configuration by combining an arsenide heterostructure
comprising a GaAs/AlAs DBR and InGaAs quantum wells with a
one-dimensional SiO\textsubscript{2} grating whose refractive index is substantially
lower than that of the underlying semiconductor structure. The
observation of lasing in this configuration directly demonstrates that
conventional index-guided in-plane confinement is not required for the
formation of a high-\emph{Q} DBR-BIC cavity. Lasing from the antisymmetric mode
associated with an SP-BIC-derived mode is evidenced by the nonlinear
light--light characteristics, pronounced linewidth narrowing, and the
evolution of photon statistics toward coherent emission. {} Furthermore, lasing observed for
structures with different grating periods demonstrates that the emission
wavelength can be controlled geometrically while retaining the same
underlying epitaxial design.

The presented approach provides a flexible route for integrating
BIC-based high-\emph{Q} cavities with established semiconductor wafer
technologies, ranging from hybrid dielectric--semiconductor structures
to fully monolithic semiconductor implementations. By removing the
conventional in-plane index guiding requirement and relaxing the
substrate-side subwavelength constraint on the lattice period, it opens
a broader design space for semiconductor BIC devices, including
electrically injected lasers, large-area coherent emitters, and
integrated photonic systems with enhanced light--matter interaction.
More broadly, the demonstrated combination of symmetry protection with
DBR-controlled suppression of substrate-directed radiation provides an
alternative strategy for engineering photonic states in open
semiconductor systems.

\section*{Acknowledgments}

A.S. M.E. J. M. and K.B. acknowledge the support by the statutory funds of the Łukasiewicz Research Network – Institute of Microelectronics and Photonics. The work was partially financed under the National Recovery Plan within the project “Microelectronics and Photonics Competence Center” (contract No. KPOD.01.18-IW.03-0011/23) and the project “Silicon Microelectronics and Microassembly Center” (contract No. KPOD.01.18-IW.03-0007/24). We acknowledge the support of the Foundation for Polish Science (FNP) co-financed by the European Union under the European Funds for a Smart Economy Programme, under the project TEAM NET FENG.02.03–IP.05–0021/24. This work has been completed while K.B. was a Doctoral Candidate in the Interdisciplinary Doctoral School at the Lodz University of Technology, Poland.

\FloatBarrier
\bibliographystyle{preprint}
\bibliography{references}
\end{document}